\documentclass[letterpaper,twocolumn,10pt]{article}
\usepackage{usenix2019_v3}

\usepackage{amsmath,amssymb}
\usepackage{graphicx}
\usepackage{booktabs}
\usepackage{multirow}
\usepackage{array}
\usepackage{xspace}
\usepackage{enumitem}
\usepackage{pifont}
\usepackage{soul}
\usepackage{subcaption}
\usepackage{tikz}
\usepackage{algorithm}
\usepackage[noend]{algpseudocode}
\algrenewcommand\algorithmicprocedure{\textbf{on}}
\newcommand{\sys}{Dresha\xspace}
\newcommand{\myparagraph}[1]{\vspace{2pt}\noindent\textbf{#1}}
\newcommand{\stepno}[1]{\ding{\numexpr201+#1\relax}}
\newcommand{\property}[2]{\textbf{\ul{\mbox{\ding{72}}~Property~#1: #2}}}

\newif\ifreview \reviewfalse

\newcommand{\ph}[1]{\ifreview{\color{blue}\textbf{XX}}\else XX\fi}

\begin{document}
\date{}
\title{\Large \bf Dedicated Results Without Dedicated GPUs: Whole-GPU Sharing with Dresha}
\author{{\small\begin{tabular}[t]{@{}c@{}}{\rm Yicheng Xing}\\ Tsinghua University\\ {\rm Beijing, China}\\ {\rm xingyc23@mails.tsinghua.edu.cn}\end{tabular}}
\and
{\small\begin{tabular}[t]{@{}c@{}}{\rm Dahu Feng}\\ Tsinghua University\\ {\rm Beijing, China}\\ {\rm fengdh21@mails.tsinghua.edu.cn}\end{tabular}}
\and
{\small\begin{tabular}[t]{@{}c@{}}{\rm Luping Shi}\\ Tsinghua University\\ {\rm Beijing, China}\\ {\rm lpshi@tsinghua.edu.cn}\end{tabular}}
\and
{\small\begin{tabular}[t]{@{}c@{}}{\rm Rong Zhao}\\ Tsinghua University\\ {\rm Beijing, China}\\ {\rm r\_zhao@tsinghua.edu.cn}\end{tabular}}}
\maketitle

\begin{abstract}
The rise of large language models (LLMs) has made GPUs scarce.
Two classes of workloads compete for them.
Resident workloads include LLM inference and training, and burst tests include kernel tuning and smoke tests.
Burst tests require accurate timing, correct results and fault isolation, so each test runs alone on a dedicated GPU.
Tests must also start promptly, so teams reserve many GPUs, which remain mostly idle.
To avoid this waste, tests could share GPUs with each other and with resident workloads, and even harvest their idle
bubbles and unused memory.
However, existing sharing mechanisms distort test results or severely slow down resident workloads.

We present \sys, a GPU-sharing layer between applications and the GPU driver that modifies neither.
With stream-boundary switching, \sys hands over the whole GPU between kernels or in idle bubbles without losing state,
providing millisecond-scale exclusive windows with dedicated-GPU performance.
An elastic isolation domain confines each test's faults to a private context and virtualizes reserved memory for
on-demand, in-place reassignment.
Finally, an SLO-aware co-scheduler budgets every window against each workload's target, keeping services within their
SLOs.
In our evaluation, test timings stay within 1\% of dedicated GPUs at the median and resident workloads meet their
targets.
\end{abstract}

\section{Introduction}
\label{s:intro}

\begin{figure}[t]
\centering
\includegraphics[width=\linewidth]{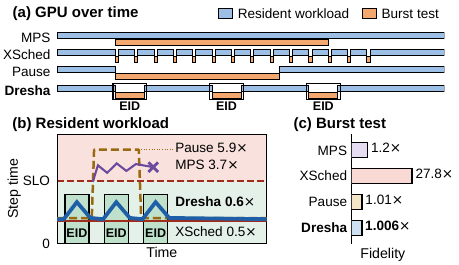}
\caption{(a) Sketch of four ways to share a GPU. (b) Step time of the resident workload against its SLO. (c) Timing fidelity of the burst test at p95.}
\label{f:overview}
\end{figure}
GPUs are the scarce resource of the era of large language models (LLMs), and two classes of workloads compete for
them.
\textbf{Resident workloads}, i.e., LLM inference services~\cite{vllm-sosp23,sglang}, training jobs and model
evaluations, run for hours to days.
Starting one is expensive, because it has to load its model and reserve its GPU memory, so it keeps its GPUs for its
whole lifetime.
\textbf{Burst tests}, i.e., GPU kernel tuning, smoke tests and correctness tests, need a GPU for a short time, but
they require accurate timing, correct results and fault isolation (\S\ref{s:back-needs}).
For example, a developer, an autotuner~\cite{ansor-osdi20} or a coding agent~\cite{kernelbench} keeps or discards a
version of a kernel according to its measured time, so this time must match the time on a dedicated GPU.
A burst test also has to start immediately, so that developers and agents can iterate quickly.

\begin{figure*}[t]
\centering
\includegraphics[width=\textwidth]{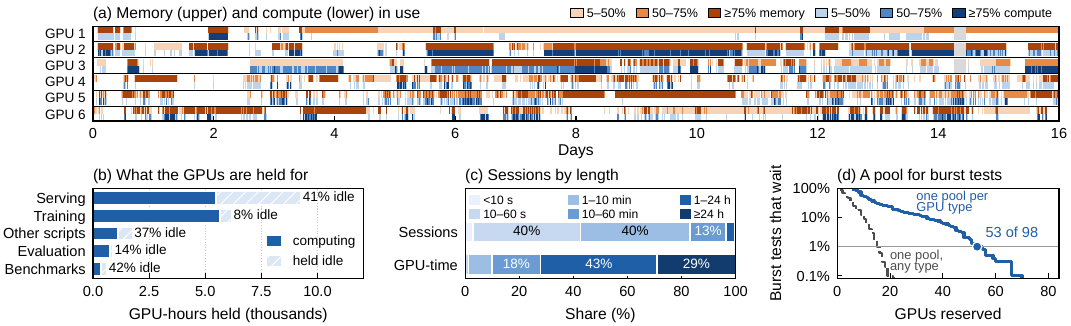}
\caption{GPU use in a shared cluster over two weeks. (a) Six GPUs in different servers. (b)--(d) All 98 GPUs.}
\label{f:trace}
\end{figure*}

Today, developers meet these requirements by running each burst test on a dedicated GPU, so the GPUs reserved for
burst tests are idle most of the time.
In a trace of a shared cluster that spans over two weeks (Fig.~\ref{f:trace}), a pool that lets 99\% of the burst
tests start without waiting needs 53 of the 98 GPUs, and these GPUs are busy only 3\% of the time.
The GPUs of resident workloads are not fully used either (\S\ref{s:back-workloads}).
A service is idle between requests, the workers of a distributed training job wait for each other, and most of the
memory that an inference engine reserves holds no data.
The natural remedy is to let burst tests share GPUs with each other and with resident workloads, and even use their
idle time and unused memory.
However, as Fig.~\ref{f:overview} shows, existing GPU sharing mechanisms protect only one side
(\S\ref{s:back-existing}).
Preemptive schedulers~\cite{reef-osdi22,tgs-nsdi23,tally-asplos25}, e.g., XSched~\cite{xsched-osdi25}, and
MPS~\cite{nvidia-mps} let the kernels of the burst test wait behind or run alongside those of the resident workload,
and this time ends up in the measurement.
Under MPS, a fault of the test can also terminate the service.
Conversely, making the whole timed section of a benchmark exclusive, as KREX~\cite{krex} does among concurrent
benchmarks, preserves accuracy, but it blocks a service far longer than its SLO allows.

Our key observation is that three properties of the GPU stack and these workloads make millisecond-scale, whole-GPU
sharing possible without migrating state or modifying applications.
\property{1}{a drained GPU holds no execution state.}
All GPU work enters through a narrow driver submission interface with at most tens of milliseconds queued in
flight, and none during CPU compilation or while a workload waits.
Once a workload's streams drain, its compute units hold no execution state while its driver context, weights and
compiled graphs remain intact, permitting an instant handover of the whole GPU.
\property{2}{reserved GPU memory can be reassigned in place.}
A test needs the memory that it would have on a dedicated GPU, because a kernel can run several times slower when
little memory is free, even on an otherwise idle GPU.
Modern GPU virtual memory decouples virtual address ranges from physical memory chunks, so unused regions of
an engine's reservation can be unmapped and reassigned in place while its pointers and graphs stay valid.
\property{3}{when and how long a workload can yield its GPU is visible from outside.}
The token stream of a service and the communication calls of a training job show, without changes to the
application, when the workload waits and how long it can be paused without missing its target, which is typically
tens to hundreds of milliseconds.

Building on these properties, we present \sys, a GPU-sharing layer between applications and the GPU driver that
modifies neither.
Since a test needs the whole GPU only for single millisecond runs rather than its whole timed section, \sys overlaps
the CPU work of tests and grants their GPU work exclusive millisecond \emph{windows}, paired with leases on unused
reserved memory.
\sys enables burst tests to share GPUs with each other, run in the idle bubbles of resident workloads, and share
GPUs while those workloads are busy.

\textbf{First,} based on \textbf{Property~1}, \emph{stream-boundary switching} (\S\ref{s:switch}) hands over the whole GPU once
the streams of a workload have drained.
It returns a wrapper whenever the CUDA runtime looks up a driver function that submits work, and every wrapper checks
a gate before it submits, so that \sys can hold new work back without modifying the application.
It reaches a boundary in an idle bubble, or it induces a pause that stops all GPUs of a workload at the same
position.

\textbf{Second,} based on \textbf{Property~2}, an \emph{elastic isolation domain} (EID, \S\ref{s:sandbox}) runs each
burst test in a private context, which confines its faults.
It grants the test GPU time and reserved memory only under leases, which expire by themselves and which the resident
workload can revoke, since a short test can be run again.
It recognizes the single timed runs of an unmodified test, its \emph{trials}, and fits each of them into one lease,
and when the engine needs its
memory back, it terminates the test and returns the memory.

\textbf{Third,} based on \textbf{Property~3}, an \emph{SLO-aware co-scheduler} (\S\ref{s:sched}) decides when a
window opens and how long it lasts,
so that resident workloads stay within their targets.
It converts the target of each workload into a budget and charges every window its full cost against it, since a
pause delays the requests in flight, distorts the latencies on which the budget is based, and fills the
cache of a service.
It also shares the windows among concurrent tests, whose CPU work overlaps.

We implement \sys for unmodified vLLM, SGLang and PyTorch (\S\ref{s:impl}) and evaluate it on H100 and H200 GPUs
next to inference services and distributed training jobs.
On one serving GPU at medium load, \sys is the only one of nine sharing methods that meets the SLO of the service,
keeps the timings of the tests accurate, and keeps up with the arriving tests.
Across our experiments, median timings stay within 1\% of a dedicated GPU, resident workloads keep the targets that
they meet alone, and burst tests run in their bubbles and unused reserved memory.\footnote{\sys is open source at \url{https://github.com/myonie-git/PAOD}.}

\section{Background and Motivation}
\label{s:back}

\subsection{Workloads and Sharing Opportunities}
\label{s:back-workloads}

Prior studies of production clusters report that GPUs are often allocated but
underutilized~\cite{philly-atc19,mlaas-nsdi22,helios-sc21}.
Fig.~\ref{f:trace} shows the same pattern in a trace of a shared cluster with 13 servers and 98 GPUs over two weeks.
As Fig.~\ref{f:trace}a and b show, a GPU that a resident workload holds keeps its memory allocated, whereas its
compute is used in bursts, and inference services leave about 40\% of the time that they hold idle.
As Fig.~\ref{f:trace}c shows, most sessions end within ten minutes, and together they use only about a tenth of the
GPU-time.
We take these short sessions as the burst tests of the trace.
Since sharing a GPU would affect its result, a burst test needs a free GPU, and a straightforward way to guarantee
one is to reserve a pool.
In the replay of Fig.~\ref{f:trace}d, however, the pool must hold 53 of the 98 GPUs before 99\% of the burst tests
start without waiting, and its GPUs are then busy only 3\% of the time.

\begin{figure}[t]
\centering
\includegraphics[width=\linewidth]{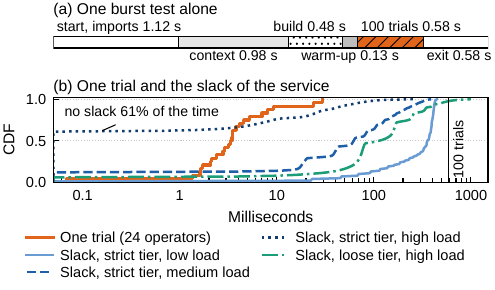}
\caption{(a) Phases of one burst test running alone on an H100. (b) Length of one trial against the slack of the service.}
\label{f:obs}
\end{figure}

\myparagraph{Burst tests.}
\label{s:back-needs}
A typical burst test is a benchmark command.
It starts a process, compiles a kernel, warms it up, and then runs it for about a hundred timed trials, which take only a small
part of the command, as Fig.~\ref{f:obs}a shows.
A burst test has three requirements.
First, it requires \textbf{accurate timing}, i.e., its reported time must equal the time on a dedicated GPU and must be
the same in repeated runs~\cite{kalibera-ismm13,hoefler-sc15}, although measurements are easily biased by their
environment~\cite{mytkowicz-asplos09,maricq-osdi18}.
Second, it requires \textbf{correct results}, i.e., the same output as in a standalone run.
Third, it requires \textbf{fault isolation}, i.e., a crash must neither be triggered by a neighbor nor propagate to
one.
A dedicated GPU satisfies all three, which is why developers insist on one.

\myparagraph{Resident workloads.}
A resident workload has a target, i.e., steady progress for a training job and a bound on tail latency, the
service-level objective (SLO), for an inference service.
We use the two SLO tiers of MLPerf~\cite{mlperf-isca20,mlperf-rules}, which bound the p99 time to first token (TTFT) and time
per token at 0.5\,s and 30\,ms, or at 2\,s and 100\,ms.
We call the former the strict tier and the latter the loose tier.

\begin{table*}[t]
\centering
\footnotesize
\begin{tabular}{lrrccrrcc}
\toprule
 & \multicolumn{2}{c}{Service p99 (ms)} & \multicolumn{2}{c}{Runs within tier} & Reading & Burst tests & Fault & Reserved \\
Method & first token & per token & strict & loose & median / 95th pct. & per min & isolation & memory \\
\midrule
Service only & 109 & 12 & 3/3 & 3/3 & -- & -- & -- & -- \\
Direct sharing & 197 & 27 & 3/3 & 3/3 & 1.89 / 2.24 & 8.4 & yes & no \\
Wait for an idle service & 111 & 12 & 3/3 & 3/3 & -- & 0.0 & yes & no \\
Pause, whole command & 86{,}872 & 453 & 0/3 & 0/3 & 1.00 / 1.01 & 8.2 & yes & no \\
Pause, timed part & 2{,}957 & 37 & 0/3 & 0/3 & 1.00 / 1.01 & 8.4 & yes & no \\
MPS & 1{,}847 & 23 & 0/2 & 2/2 & 1.03 / 1.23 & 8.1 & no & no \\
MPS, benchmark capped at 25\% & 133 & 15 & 2/2 & 2/2 & 4.86 / 6.72 & 7.9 & no & no \\
XSched, level 1 & 123 & 14 & 2/2 & 2/2 & 3.19 / 27.8 & 3.1 & yes & no \\
XSched, level 3 & 151 & 17 & 2/2 & 2/2 & 79.9 / 200 & 0.4 & yes & no \\
\midrule
\sys & 116 & 17 & 3/3 & 3/3 & 1.00 / 1.01 & 8.3 & yes & yes \\
\bottomrule
\end{tabular}

\caption{Existing methods and \sys sharing one H100 between a resident workload and burst tests.}
\label{t:baselines}
\end{table*}

\myparagraph{Sharing opportunities.}
A resident workload leaves both time and memory unused.
A service is idle between requests, and the workers of a distributed training job wait for each other.
Such bubbles take almost a third of the time in a pipeline-parallel job on four GPUs.
An inference engine reserves most of its GPU for its key-value (KV) cache when it starts, and much of this
reservation usually holds no data.
For the service of \S\ref{s:back-existing} at medium load, i.e., at half of the highest request rate that it
sustains, this is 93\% of the reservation.
Moreover, a service that is busy can still be paused for a short time.
We call the time for which it can be paused at an instant without violating its tier its \emph{slack}.
As Fig.~\ref{f:obs}b shows, a trial takes a few milliseconds, whereas the slack is typically tens to hundreds of
milliseconds, unless the service runs close to its SLO.

\subsection{Limitations of Existing Sharing Methods}
\label{s:back-existing}

Table~\ref{t:baselines} compares how eight existing methods share a GPU between the two classes.
One H100 serves Llama-3.1-8B with vLLM at medium load, while benchmark commands for 24 KernelBench
operators~\cite{kernelbench} arrive at 8 per minute (\S\ref{s:eval-setup} describes the protocol).
We call the time that a command reports divided by its time on a dedicated GPU its \emph{reading}.
The last row shows \sys, which \S\ref{s:eval} evaluates.

\myparagraph{Running both at once distorts the measurement.}
\emph{Direct sharing} leaves the scheduling to the driver, MPS~\cite{nvidia-mps} runs both processes through
NVIDIA's Multi-Process Service, and XSched~\cite{xsched-osdi25} preempts the benchmark in favor of the service.
Level 1 of XSched holds back kernels that have not been launched, and level 3 also interrupts running kernels.
In all three, the kernels of the benchmark wait behind or run alongside those of the service, and this time is
included in the measurement.
The median reading is $1.9\times$ under direct sharing and $3.2\times$ or more under XSched, which also completes
fewer than half of the arriving tests.
MPS is close at the median, but it is not repeatable, and the service violates its strict tier.
Under MPS, a test that is killed or writes out of bounds also takes the engine down with it
(\S\ref{s:eval-sandbox}).

\myparagraph{Capping or partitioning the GPU measures a smaller GPU.}
With the benchmark capped at a quarter of the compute units, MPS keeps the service within its tier, but the median
reading rises to $4.9\times$.
MIG~\cite{nvidia-mig} likewise times a test on a fraction of the GPU, and the resident workload loses this fraction
for as long as the partition exists.
A measurement on a CPU can use a dedicated core, whereas a GPU has no such core.
Thus, on a GPU the isolation has to be in time.

\myparagraph{Exclusive access for a whole timed section violates the SLO.}
The remaining methods give the benchmark the GPU to itself.
When the service is paused during the timed section or the whole command, the readings are exact.
However, the service then violates even its loose tier.
Switching the GPU back and forth costs time as well, although a switch at the right instant has nothing to save or
restore (\S\ref{s:switch}).
When the benchmark instead waits until the service is idle, it almost never runs, because the service is almost never
idle for as long as a command takes.

\myparagraph{Reserved memory stays out of reach.}
None of the eight existing methods can use the memory that the engine has reserved.
With the default memory setting of the engine, only a few GiB of the GPU are free, and a test that needs more fails
with an out-of-memory error (\S\ref{s:eval-memory}).

\myparagraph{Root cause.}
The methods that share the GPU in time fail for the same reason.
The service is protected only if the benchmark can yield at any moment, whereas the benchmark is accurate only if its
timing is not interrupted.
The two requirements conflict as long as the unit of exclusion is a whole timed section, which lasts longer than the
slack of the service.
\sys therefore makes a single trial the unit of exclusion.
It also runs each test in a private context and lends it the unused part of the reserved memory.

\section{\sys Overview}
\label{s:overview}

\sys has to meet the three requirements of burst tests (\S\ref{s:back-needs}) and the target of the resident workload
at the same time, without modifying the driver or the applications.

\begin{figure}[t]
\centering
\includegraphics[width=\linewidth]{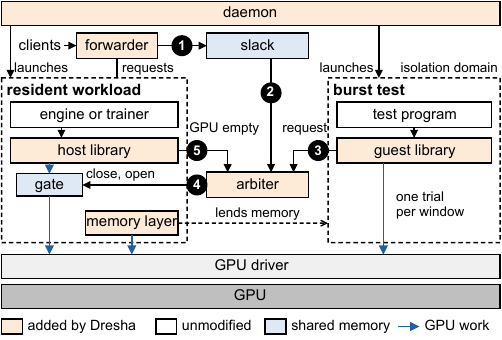}
\caption{Architecture of \sys and steps of one window.}
\label{f:arch}
\end{figure}

Fig.~\ref{f:arch} shows the components of \sys.
When a burst test arrives, a \emph{daemon} started by the administrator admits it by its memory need.
If the test needs more memory than is free, a \emph{memory layer} in the resident workload lends it unused reserved
memory under a lease that lasts for the whole test.
The CPU work of the test, e.g., starting its process and compiling, then proceeds next to the resident workload and
other tests.

The GPU work of the test runs in \emph{windows}, i.e., leases on the whole GPU for a few to a few tens of
milliseconds, and steps \stepno{1}--\stepno{5} show one window next to a busy inference service.
A \emph{forwarder} relays the requests, so it observes every token, and publishes the slack of the service in
shared memory~\stepno{1}, where the \emph{arbiter} of the machine reads it~\stepno{2}.
The \emph{guest library}, which is preloaded into the burst test, recognizes its trials and requests a window for the
next trial~\stepno{3}.
When the slack allows a window, the arbiter closes the \emph{gate} of the GPU, i.e., a flag in shared memory that
blocks new submissions~\stepno{4}.
The \emph{host library}, which is preloaded into the resident workload, wraps the submission calls of the driver.
Its wrappers check the gate before they submit work, and the library reports when all submitted work has left the
GPU~\stepno{5}.
The trial then runs alone, and the arbiter opens the gate when the window ends.
While a service has no request in flight or a worker of a training job waits for a peer, the GPU is empty anyway, and
a window in such a bubble needs no pause.
The host library detects the waits of a training job, since it also wraps communication calls.
Concurrent tests take turns, so every trial still runs alone.
While no test waits, the gate stays open, and the resident workload performs as without \sys
(\S\ref{s:eval-switch}).

These steps rest on the three techniques of \sys.
Stream-boundary switching (\S\ref{s:switch}) is the hand-over in steps \stepno{4} and \stepno{5} and in bubbles.
The elastic isolation domain (\S\ref{s:sandbox}), which the guest library and the memory layer enforce, confines a
test to a private context and to its leases on GPU time and memory.
The SLO-aware co-scheduler (\S\ref{s:sched}), i.e., the forwarder and the arbiter, decides when a window opens and
how long it lasts.

Resident workloads and burst tests are launched through the daemon, which preloads the corresponding libraries.
A resident workload states its target when it starts, and a burst test states its GPU, its memory need and a time
limit.

\section{Stream-Boundary Switching}
\label{s:switch}

A switch has to hand a burst test an empty GPU and return the GPU to the resident workload as the workload left it.
By Property~1, a workload whose streams are empty holds no execution state on the GPU.
\sys therefore switches a GPU only at a \emph{stream boundary}, i.e., an instant at which no thread of the workload
is inside a submission and all streams of the workload are empty.
At a stream boundary nothing has to be saved, reset or migrated, and the burst test finds a GPU that executes nothing
else.
Reaching a stream boundary in an unmodified workload poses three problems.
\sys has to see every submission and stop the workload without losing one (\S\ref{s:switch-where}).
A busy workload has to drain quickly, and on all of its GPUs at the same position (\S\ref{s:switch-clean}).
A workload that has emptied its GPU must not resume inside the window (\S\ref{s:switch-bubble}).

\begin{figure}[t]
\centering
\includegraphics[width=\linewidth]{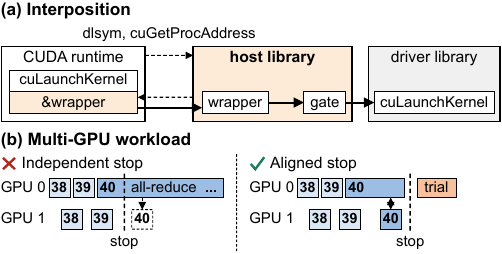}
\caption{Stream-boundary switching. The numbers in (b) are the launches of the workload on each GPU.}
\label{f:mech}
\end{figure}

\subsection{Submission Gate}
\label{s:switch-where}

All calls that submit work to the GPU pass through the CUDA driver API, the lowest documented interface of the GPU
stack, whichever library issues them, so \sys interposes there.
A higher layer would miss work.
For example, XSched~\cite{xsched-osdi25} as released does not schedule the default stream, on which engines such as
vLLM run all of their computation.

\myparagraph{Interposition.}
An application does not link the driver library, \texttt{libcuda.so}.
Instead, the CUDA runtime opens it at run time and obtains each entry point as a pointer.
It looks up a few of them with \texttt{dlsym} and asks the driver for the rest, by name and version, through
\texttt{cuGetProcAddress}.
A function named \texttt{cuLaunchKernel} in a preloaded library is therefore never called.
As Fig.~\ref{f:mech}a shows, the host library, which is preloaded into the process with \texttt{LD\_PRELOAD},
intercepts the lookups instead.
It defines its own \texttt{dlsym} and returns a wrapper for \texttt{cuGetProcAddress}, so that it sees every lookup.
At the first lookup of a driver function, it reads the table of exported functions of the loaded driver library.
It assigns a wrapper to each function that it has to see, above all those that submit work to the GPU, i.e., kernel
and graph launches, copies and fills.
From then on, a lookup that yields the address of such a function returns the wrapper.
When PyTorch inside vLLM later launches a kernel, the pointer that the runtime holds for \texttt{cuLaunchKernel} leads
to the wrapper.
Since the library compares addresses rather than names, it also covers the versioned variants of an entry point and
the variants for the per-thread default stream.
It returns all other functions unchanged, and if it cannot read the table, it leaves the process untouched.
It needs neither root privileges nor a kernel module.

\begin{algorithm}[t]
\caption{Gate check of a wrapper, and the keeper thread.}
\label{a:gate}
\begin{algorithmic}[1]
\small
\Procedure{submission}{$f$, \textit{args}}\Comment{in the calling thread}
  \State $\mathit{busy} \gets \mathit{busy} + 1$
  \While{the gate is closed and within its hard limit}
    \State $\mathit{busy} \gets \mathit{busy} - 1$
    \State sleep until the gate opens or the limit passes
    \State $\mathit{busy} \gets \mathit{busy} + 1$
  \EndWhile
  \State call $f(\textit{args})$ of the driver
  \State $\mathit{busy} \gets \mathit{busy} - 1$
\EndProcedure
\Procedure{closing of the gate}{}\Comment{in the keeper thread}
  \State wait until the arbiter closes the gate
  \State wait until $\mathit{busy} = 0$
  \ForAll{contexts $c$ of the process on this GPU}
    \State \texttt{cuCtxSetCurrent}($c$); \texttt{cuCtxSynchronize}()
  \EndFor
  \State acknowledge to the arbiter
\EndProcedure
\end{algorithmic}
\end{algorithm}

\myparagraph{Gate protocol.}
Every wrapper checks a \emph{gate}, i.e., one word per GPU in shared memory, before it submits.
A thread that finds the gate closed sleeps on it with a futex until the gate opens or a hard limit passes
(\S\ref{s:sandbox-time}), and a thread that finds it open continues without a system call.
To stop a workload, the arbiter closes the gate.
Closing must not lose a submission, because a thread that has just passed the gate could submit work after \sys has
concluded that the GPU is empty.
Algorithm~\ref{a:gate} shows the protocol that rules this out.
A thread that is about to submit first marks itself as busy and then reads the gate, whereas the arbiter first closes
the gate, and a \emph{keeper} thread inside the host library then waits for the busy threads to return.
Since both sides write before they read, with sequentially consistent atomic operations, either the thread sees the
closed gate and backs off, or the keeper sees the busy thread and waits for it.
The keeper then synchronizes every context of the process, which returns once all its streams are empty, and reports
the boundary to the arbiter.

\label{s:switch-handover}
The arbiter then grants the GPU to one burst test until a deadline (\S\ref{s:sandbox-time}).
Before the test returns the GPU, its guest library drains its work in the same way, so the resident
workload resumes on an empty GPU when the arbiter opens the gate, and its threads continue where they stopped.

\subsection{Induced Pauses}
\label{s:switch-clean}

While a resident workload is busy, \sys reaches a stream boundary by inducing a pause, i.e., it closes the gate and
lets the submitted work drain.
An inference engine queues only one or two decoding steps ahead, so the drain takes ten to twenty milliseconds
(\S\ref{s:eval-switch}).
The drain executes work that the service has submitted anyway, so it delays the service only in the tail.
Since a tier constrains the tail, the co-scheduler counts the drain as part of the pause (\S\ref{s:sched-slack}).
A training job submits further ahead.
When the gate of a fine-tuning job closes at an arbitrary submission, the drain takes 60\,ms at the median.
\sys therefore closes the gate where a job reaches a stream boundary by itself, i.e., at a blocking copy
to the host such as reading the loss, where the drain takes 0.04\,ms.

\myparagraph{Multi-GPU workloads.}
A service that runs one model on multiple GPUs with tensor parallelism has one worker process per GPU.
The workers execute the same sequence of kernel launches at their own pace, and a collective operation among them,
e.g., an all-reduce, waits on its GPU until every peer has launched the matching one.
Stopping each worker at its own gate therefore deadlocks, as the left of Fig.~\ref{f:mech}b shows.
When the gate closes after one worker has launched an all-reduce and before its peer has, the GPU of the first never
drains.
\sys therefore stops the workers at a consistent position (Fig.~\ref{f:mech}b, right).
Each host library counts its launches, and when the gate closes, a worker that is behind continues until it catches up
with the others.
Where the engine launches whole graphs, the library counts only these, which marks the position more reliably
(\S\ref{s:eval-ablation}).

\subsection{Idle Bubbles}
\label{s:switch-bubble}

\begin{figure}[t]
\centering
\includegraphics[width=\linewidth]{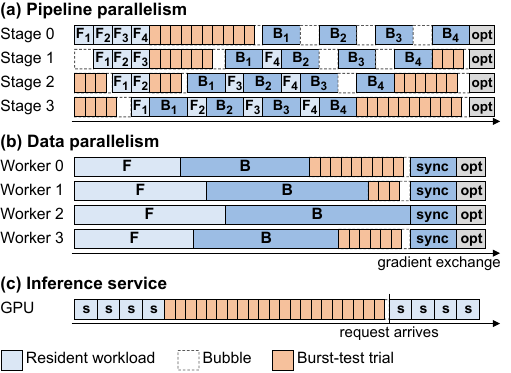}
\caption{Bubbles of three resident workloads, filled with the trials of a burst test. F, B, opt and s stand for forward passes, backward passes, the optimizer step and decoding steps.}
\label{f:bubble}
\end{figure}

A resident workload also empties its GPU by itself, i.e., in a
\emph{bubble}~\cite{gpipe-neurips19,pipedream-sosp19,megatron-sc21,freeride,pipefill}.
A service is in a bubble while it has no request in flight, and a worker of a distributed training job while it waits
in a communication call for data that a peer has not produced yet, as Fig.~\ref{f:bubble} illustrates.
In a bubble the GPU reaches a stream boundary as soon as its last queued kernel finishes, so no pause is needed.
\sys only has to keep the workload from resuming inside the window, and it has to end the window when the awaited
event occurs.

For a service, the awaited event is the next request.
The forwarder reports when no request is in flight, and the arbiter then closes the gate without a drain.
A request that arrives during the window is held at the gate only until the arbiter has revoked the window
(\S\ref{s:sandbox-time}).

For a training job, the awaited event is the arrival of data from a peer, and the host library also interposes on the
communication library.
When a worker enters a receive or a collective operation whose data is not ready yet, the library synchronizes the
context of the worker, withholds the call, and reports the boundary.
Withholding the call blocks the thread of the worker, so the worker submits nothing during the window.
It does not delay the job as long as the window ends before the data arrives, because the work behind the call cannot
run earlier.
The library sees as soon as the data is ready, because every worker records an event behind the data that it sends
and publishes in shared memory when this event has fired.
Every worker also publishes which data it awaits and sends in each call.
The window is sized to end shortly before the data is expected, by an estimate from earlier steps
(\S\ref{s:sched-progress}), and the library then issues the real call, so that the transfer still starts the moment
the peer is ready.

Withholding a call must not stall the job.
A call that only receives can always be withheld, since no peer waits for it.
A call that also sends is withheld only as long as the peer does not need this send in order to produce the awaited
data, which the library checks against what the peer has published.
With data parallelism, a worker that finishes its backward pass early waits in the first collective operation of the
gradient exchange, and the library withholds this collective until every other worker has reached it.

\section{Elastic Isolation Domains}
\label{s:sandbox}

A burst test and a resident workload can share a GPU only if neither can harm the other.
The driver already isolates the address spaces of two processes, but it lets a process take GPU
time and memory from its neighbor without regard to the neighbor's SLO.
Therefore, \sys runs every burst test in an \emph{elastic isolation domain}.
The domain isolates faults, because the test keeps a private context (\S\ref{s:sandbox-faults}).
It is elastic, because the GPU time and memory that it holds have no fixed size.
It holds both only under \emph{leases}, i.e., grants with a term~\cite{leases-sosp89} that expire by themselves and
that the resident workload can revoke earlier (\S\ref{s:sandbox-time}, \S\ref{s:sandbox-memory}).
A revocation need not save any state of the test, because a trial that loses its lease can be measured again
and a whole test can be run again.

\subsection{Fault Containment}
\label{s:sandbox-faults}

The fault boundary of a domain is the process.
\sys keeps the resident workload and the burst test in separate processes, each with its own context in the driver.
Under MPS, in contrast, both run through one server process, and a fatal fault of one client is reported to all
clients on the GPU~\cite{nvidia-mps}.
When a burst test fails, the driver destroys only the context of the test and frees its memory, so nothing of the
test remains on the GPU, and memory that the test had borrowed returns to the engine (\S\ref{s:sandbox-memory}).
The arbiter checks every few milliseconds whether the process that holds a window is alive.
It ends the window as soon as the process is gone, and at the deadline in any case, so a crash costs the resident
workload at most the rest of one window (\S\ref{s:eval-sandbox}).

\subsection{Window Leases}
\label{s:sandbox-time}

A window leases the whole GPU until a deadline that the arbiter derives from the budget of the resident workload
(\S\ref{s:sched}).
The guest library fits the test into such leases.

\myparagraph{Recognizing trials.}
A wait inside a trial counts toward the time that the test measures, whereas between two trials the test can wait
arbitrarily long without affecting the result.
The unit that a lease has to cover is therefore one trial, and the guest library finds the trials without changes to
the test.
It interposes on the driver API inside the test, as the host library does inside the resident workload, and observes
how the test times its work.
A program that times GPU work creates events with timing enabled, records one on a stream before the work and
another one after it with \texttt{cuEventRecord}, and later reads the time between the two with
\texttt{cuEventElapsedTime}.
The library treats the work between two such events on one stream as a trial.
It ignores events created without timing, which can only serve synchronization.
All other GPU work of the test, e.g., its warm-up, also runs only inside windows, so the test never competes with the
resident workload outside its leases.

\myparagraph{Keeping trials whole.}
The library estimates the duration of a trial from the warm-up and from the previous trials.
It starts a trial only if the trial fits before the deadline, and otherwise it returns the GPU and waits for the next
window.
Work that fits no window, e.g., a smoke test, is cut between two submissions.

\myparagraph{Expiry and revocation.}
A lease ends whether or not its holder cooperates.
At the deadline, or earlier when the event occurs for which the resident workload waits in a bubble, the arbiter
revokes the window and lets the workload continue.
A trial that has not finished by then submits the rest of its work in the next window, and \sys marks its reading.
Revocation stops the submissions of the test, but it cannot remove a kernel that is already running, so a kernel
that never ends would share the GPU with the resident workload from then on.
\sys therefore terminates a burst test that is still on the GPU when a grace period after the revocation has passed
(\S\ref{s:eval-sandbox}).
A lease also ends if the arbiter fails, because the gate opens by itself at its hard limit of 250\,ms
(\S\ref{s:switch-where}).

\myparagraph{Verifying exclusivity.}
\label{s:sandbox-evidence}
\sys verifies each lease rather than assuming that it was honored.
The host library counts the submissions of the resident workload, and the arbiter reads these counters when it grants
the GPU and when it takes it back.
A reading is verified if the resident workload submitted nothing during the window and the trial ran entirely
inside it.
\sys does not change a verified reading, and it records the verdict of every trial, so that the user or the harness
can repeat the few trials that are not verified.

\subsection{Memory Leases}
\label{s:sandbox-memory}

\begin{figure}[t]
\centering
\includegraphics[width=\linewidth]{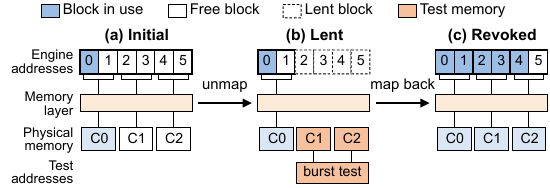}
\caption{A memory lease. Lent blocks keep their addresses, and the layer later maps their chunks back in place.}
\label{f:memlease}
\end{figure}

A burst test also needs memory, and the memory of a serving GPU is taken.
An inference engine reserves most of the GPU for its KV cache when it starts, although at low and medium load much of
this reservation holds no data (\S\ref{s:back-workloads}).
Neither side can release the unused part alone.
The driver does not know which blocks hold data, and the engine addresses the cache through fixed pointers while it
runs.
\sys therefore lends this part to burst tests under a lease, as Fig.~\ref{f:memlease} shows.

\myparagraph{Memory layer.}
A \emph{memory layer} is preloaded into the engine and takes over the driver calls that allocate and map device
memory, i.e., \texttt{cuMemAlloc} and the virtual-memory calls such as \texttt{cuMemCreate}, \texttt{cuMemMap} and
\texttt{cuMemUnmap}.
By Property~2, the physical memory behind an address range can be exchanged while the addresses stay valid.
Whichever of these calls the engine uses for its cache, the layer therefore backs the address range of the cache with
chunks of physical memory that it maps one by one, and the engine obtains the reservation that it asked for.
A small adapter, which is the only part of \sys that is specific to an engine, tells the layer which blocks of the
cache are free.
It is loaded into the scheduler of the engine at run time, so the code and the launch command of the engine stay
unchanged.
A chunk covers multiple blocks of the cache, and it can be unmapped only when all of them are free.
To lend memory, the adapter therefore takes the free blocks of such chunks out of the pool of the engine, and the
layer unmaps these chunks once all work of the engine that may still touch them has left the GPU.
The physical memory behind the chunks returns to the driver, where the burst test allocates it as usual.
No data is copied, and the pointers and the compiled graphs of the engine stay valid.

\myparagraph{Revocation and admission.}
A memory lease is revoked when the engine needs its memory back, which the co-scheduler decides from the demand of the
queued requests (\S\ref{s:sched-memory}).
The daemon then terminates the burst tests that run on lent memory, and the layer maps the chunks again at their old
addresses.
It maps them in batches, and each batch returns to the pool of the engine as soon as it is mapped, so the first
requests proceed before all memory is back.
A terminated test is started again once the GPU can lend again, which is why \sys grants memory leases only to tests
that declare a short running time.
\sys admits tests against one ledger per GPU, so that tests that start together cannot jointly exceed what is free,
and a test whose need the resident workload cannot cover does not start on this GPU.

\section{SLO-Aware Co-Scheduler}
\label{s:sched}

By Property~3, how long a resident workload can be paused without missing its target is visible from outside.
This time depends on how close the workload currently is to its target, so \sys cannot grant windows of a fixed
length.
Moreover, a window costs the workload more than its length.
The pause delays every request in flight, the delayed requests occupy the engine for longer, and the pause distorts
the very metrics from which its cost is judged.
The co-scheduler therefore converts the target of each resident workload into a \emph{budget} of GPU time
(\S\ref{s:sched-slack}, \S\ref{s:sched-progress}) and memory (\S\ref{s:sched-memory}), and it charges every window
its full cost against this budget.

\subsection{Latency Budget of an Inference Service}
\label{s:sched-slack}

A service has to keep the TTFT below $L_F$ and the time per token below $L_T$ at p99.
The forwarder relays all requests and tokens, so it knows the state of each request.
If the service is paused for a time $X$ now, every later token of every in-flight request is delayed by $X$.
The latency budget for one window is its \emph{slack}, i.e., the largest $X$ for which no request exceeds its
bounds, and three types of requests limit it.

A \emph{waiting} request, which has not produced its first token yet, arrived at time $a$ with a prompt of length
$p$ and needs a service time $R(p)$ before this token.
The forwarder fits $R$ as a linear function of the prompt length and adds the p99 of the residuals.
The pause must leave time for the remaining part of $R(p)$, and at least for one decoding step of duration $s$.
A \emph{decoding} request is bound by its time per token, which MLPerf defines as the mean over the output tokens of
a request.
Thus, a request that has run fast so far has accumulated slack, whereas a request that has just started has
accumulated none.
For a request that has emitted $n$ tokens, the first at time $f$, the forwarder conservatively assumes that the next
token may be the last one.
An \emph{arriving} request, which reaches the service while the gate is closed, waits for the rest of the pause and
then needs its own service time, for which the forwarder assumes the longest prompt $\hat{p}$ observed recently.
The bounds are
\[
\begin{array}{@{}l@{\hspace{0.55em}}l@{}}
X \le a + L_F - \mathit{now} - \max\bigl(R(p) - (\mathit{now} - a),\; s\bigr) & \mbox{(waiting)} \\[2pt]
X \le f + n\,L_T - \mathit{now} - s & \mbox{(decoding)} \\[2pt]
X \le L_F - R(\hat{p}) & \mbox{(arriving)}
\end{array}
\]

The forwarder publishes the smallest of these bounds in a shared-memory block, and the arbiter takes a value that is
no longer refreshed as no slack.
Since the slack is an estimate, the arbiter uses only a fraction of it.
It closes the gate when this fraction covers a trial, sizes the window from the slack that is left after the drain,
and reopens the gate if the rest no longer covers a trial.
When the service has no request in flight, it is in a bubble (\S\ref{s:switch-bubble}).
The window then gets the maximum length, and the arbiter revokes it as soon as a request arrives.

\myparagraph{Pacing a sequence of windows.}
\label{s:sched-pace}
The slack of the in-flight requests bounds a single window but not a sequence of windows.
If a service is paused for a share $d$ of the time, each request takes $1/(1-d)$ of its original time.
The arbiter therefore \emph{paces} the windows.
It rests after each window so that
\[ d \le 1 - \frac{T}{g\,L_T}, \]
where $T$ is the p99 time per token of the service itself and $g < 1$ leaves a margin.
In addition, $d$ never exceeds one half.

\myparagraph{Capacity.}
\label{s:sched-capacity}
A request that is served more slowly also occupies the KV cache of the engine for longer, so the cache usage grows by
about the same factor $1/(1-d)$.
The slack does not reveal this, because the latencies from which it is computed do not change until the cache is
full.
The engine then queues new requests, and the tail of the TTFT grows several times (\S\ref{s:eval-ablation}).
The forwarder therefore reads the cache usage from the metrics endpoint of the engine, takes its recent peak $u$, and
keeps the predicted usage $u/(1-d)$ below a ceiling $c$, i.e.,
\[ d \le 1 - u/c . \]
The arbiter applies the smaller of this bound and the one from pacing, and it opens no window when $u$ reaches $c$.

\myparagraph{Charging a pause once.}
\label{s:sched-own}
Both the slack and the pacing limit depend on how fast the service itself runs, and \sys disturbs this observation,
because a gap between two tokens that contains a pause looks like a slow decoding step.
If such gaps entered the estimates, the slack would shrink after every window although the service has not become
slower.
The forwarder therefore takes the pauses, which the arbiter publishes, out of the latencies before it estimates
anything.
This correction must not hide a service that has really become slower, so no window opens when the tail latency of
the service itself, or the one that clients observe, approaches the bound.

\subsection{Progress Budget of a Training Job}
\label{s:sched-progress}

The target of a training job is progress, which \sys expresses as a cap on the share of time for which the job may
be held back, i.e., its \emph{progress budget}.
An induced pause is charged against this budget with the whole time during which the gate is closed, not only with
the window, because the submitting thread of the job is blocked from the moment the gate closes
(\S\ref{s:switch-clean}).
After a pause, the arbiter leaves the job alone until the share is below the cap again.

A window inside a bubble is not charged as long as it ends before the awaited data is ready, so the co-scheduler has
to predict how long a bubble lasts.
Training is periodic, and the same communication call waits for a similar time in every step.
The host library therefore keeps one estimate per call site, which it lowers quickly when a wait turns out shorter
and raises slowly when a wait is longer.
The window ends a safety margin before the estimated arrival of the data.
If the data is ready earlier, the library ends the window, and the job waits until the running trial has finished or
a grace period has passed, which is all that a bubble can cost the job.

With data parallelism, the worker that arrives last can change from step to step.
The library therefore grants the window as a sequence of short leases and stops renewing them when the last worker
has arrived.
A burst test on a GPU of a training job first waits for a bubble, and \sys induces a pause only if no bubble has
occurred for a configurable time.

\subsection{Memory Budget and Concurrent Tests}
\label{s:sched-memory}

The free blocks of an engine are not all spare, because the requests that are queued or running will still claim
blocks for their prompts.
The adapter (\S\ref{s:sandbox-memory}) computes this demand at every scheduling step.
The memory budget is the number of free blocks minus this demand and minus a reserve that covers one request of the
maximum length.
When arriving requests consume the budget, \sys revokes the memory leases while the reserve is still intact, so that
the engine keeps admitting requests while the memory is mapped back.

\myparagraph{Concurrent burst tests.}
\label{s:sched-many}
The arbiter serves concurrent tests on a GPU in the order of their requests.
A pause of a multi-GPU service empties all of its GPUs, so a window opens on each GPU on which a test waits, and the
service pays once.

\section{Implementation}
\label{s:impl}

We implement \sys in about 11,100 lines of C and 5,000 lines of Python.
The host library, the guest library, the arbiter and the memory layer are written in C and built without the CUDA
headers, because their wrappers pass all arguments as machine words.
For the bubbles of training jobs, the host library interposes on 16 functions of NCCL.
The daemon sets the preload list of the processes that it starts, so their launch commands stay unchanged.
The daemon also manages the device-wide settings on which a measurement depends, such as the clock setting of a GPU.
It restricts which processes may open a GPU and reserves CPU cores at a fixed frequency, so that other processes do not
disturb a trial.
A window for a trial is at most 60\,ms long, the arbiter uses 70\% of the slack, the capacity rule uses $c = 0.7$ over 30\,s, and
a chunk is 8\,MiB.

\myparagraph{Use of coding agents.}
We used an AI coding agent to help run the experiments and process their data.

\section{Evaluation}
\label{s:eval}

\begin{figure*}[t]
\centering
\includegraphics[width=\textwidth]{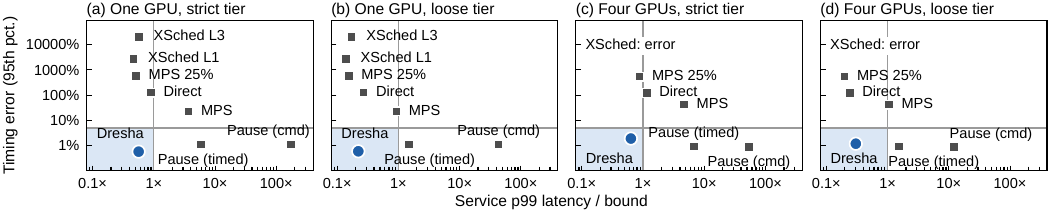}
\caption{All methods at medium load. In the shaded area, the service is within its tier and the p95 reading is within 5\%.}
\label{f:methods}
\end{figure*}

\begin{figure*}[t]
\centering
\includegraphics[width=\textwidth]{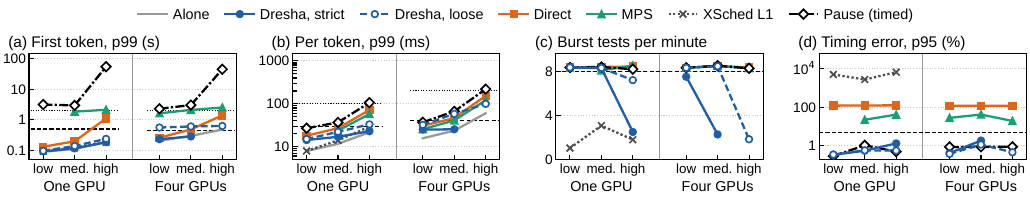}
\caption{Every method at the three loads of both services. The horizontal lines mark the bounds of the strict tier (dashed) and of the loose tier (dotted) in (a) and (b), the arrival rate in (c) and an error of 5\% in (d).}
\label{f:sweep}
\end{figure*}

\begin{figure*}[t]
\centering
\includegraphics[width=\textwidth]{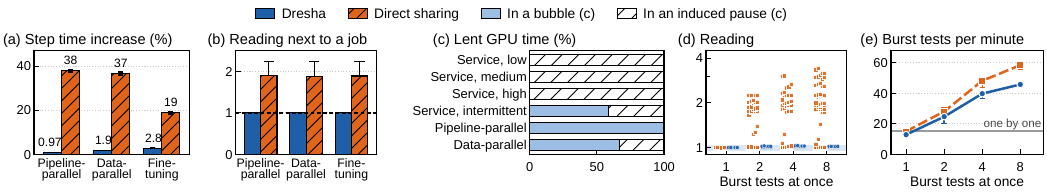}
\caption{Training jobs (a, b), the source of the lent GPU time (c) and several burst tests at once on a GPU without a service (d, e). The whiskers show the standard error of three runs in (a), the p95 in (b) and the range of three repetitions in (e).}
\label{f:jobs}
\end{figure*}

\begin{figure*}[t]
\centering
\includegraphics[width=\textwidth]{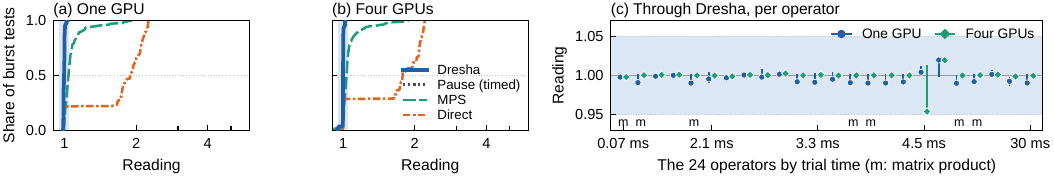}
\caption{Readings of the burst tests. Panel (c) shows the median and the range from p5 to p95 per operator.}
\label{f:accuracy}
\end{figure*}

\begin{figure*}[t]
\centering
\includegraphics[width=\textwidth]{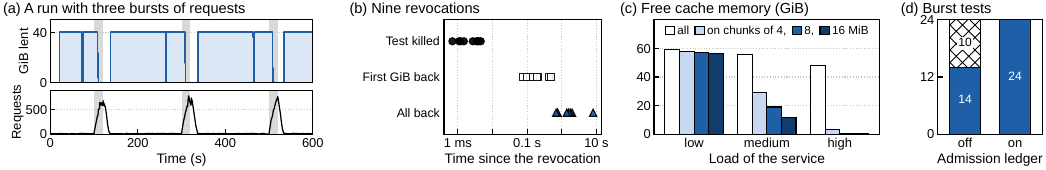}
\caption{Memory next to the single-GPU service. The shaded bands in (a) mark the bursts of requests, and the hatched part in (d) counts the burst tests that fail with an out-of-memory error.}
\label{f:lease}
\end{figure*}

\begin{figure*}[t]
\centering
\includegraphics[width=\textwidth]{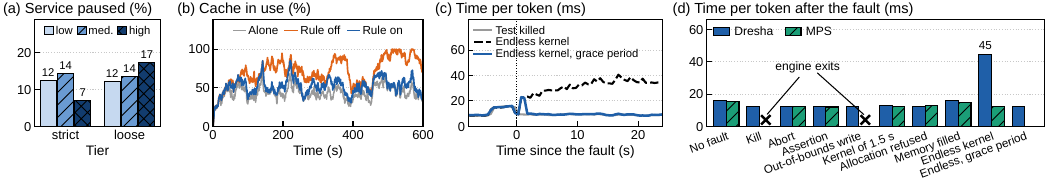}
\caption{The single-GPU service with burst tests on the same GPU. The cache in (b) holds 27\,GiB, (c) shows the median per half second over three runs, and a cross in (d) marks a fault after which the engine exits.}
\label{f:guard}
\end{figure*}

\subsection{Experimental Setup}
\label{s:eval-setup}

\myparagraph{Platform and workloads.}
The experiments use H100 and H200 GPUs with NVIDIA driver 580, PyTorch 2.14 and vLLM 0.34.0.
The single-GPU service runs Llama-3.1-8B on one H100, and the four-GPU service runs Llama-3.3-70B on four H200s
with tensor parallelism.
Requests are drawn from ShareGPT~\cite{sharegpt} and arrive at a service in an open loop following a Poisson process.
Low, medium and high load are 10\%, 50\% and 90\% of the highest rate at which a service alone stays within the loose
tier, i.e., 24 and 12 requests per second at medium load for the two services.
The tiers of the single-GPU service are those of \S\ref{s:back-needs}, and those of the four-GPU service are 0.45\,s
and 40\,ms, or 2\,s and 200\,ms~\cite{mlperf-rules}.
The loads follow the capacity of the loose tier, which is higher than that of the strict tier.
At high load, the four-GPU service is therefore within the loose tier only, and we evaluate its strict tier at low and
medium load.
The pipeline-parallel job trains a GPT model with 4.8 billion parameters with unmodified Megatron-LM over four H100s,
with eight microbatches per step, and the data-parallel job trains a GPT model with 1.3 billion parameters with
PyTorch DDP on four H100s.
The third job is a LoRA fine-tuning of Llama-3.1-8B on one GPU.

\myparagraph{Burst tests and baselines.}
The burst tests are unmodified benchmark commands for 24 level-1 operators of KernelBench~\cite{kernelbench}, which arrive in
rotation at 2 or 8 per minute, each as a new process.
As in \S\ref{s:back-existing}, a reading is the time that a test reports divided by the time of the same operator alone on the
same GPU, which we call the reference.
We compare \sys with the eight configurations of \S\ref{s:back-existing}.
Each configuration runs for 600\,s at each load.
Next to the single-GPU service at medium load with tests arriving at 8 per minute, each configuration runs with two
or three seeds (Table~\ref{t:baselines}), and we report the median.
Next to the four-GPU service, XSched does not run, because the workers of the engine abort in its interception
library at start.

\subsection{Targets of Resident Workloads}
\label{s:eval-long}

\myparagraph{Inference services.}
Fig.~\ref{f:methods} plots each method by the tail latency of the service relative to its bound and by the error of
the readings.
For the single-GPU service, \sys is the only method that keeps the service within its tier, the p95 reading
within 5\% and the tests completing at the rate at which they arrive, whereas each of the eight existing methods fails
in at least one of the three (Table~\ref{t:baselines}).
Fig.~\ref{f:sweep} extends the comparison to all three loads of both services.
With burst tests arriving at 8 per minute, both services stay within the tier that \sys protects in every run.
When \sys protects the strict tier, the p99 TTFT of the single-GPU service is 2--4\,ms higher than for
the service alone, and its time per token is 1.3--6.3\,ms higher.
When \sys protects the loose tier, it has more slack to spend, e.g., the TTFT of the four-GPU service at medium load
is 597\,ms, against 310\,ms for the service alone and a bound of 2\,s.
With SGLang 0.5 instead of vLLM and an unmodified engine, the service at medium load stays within its tier, and the
median reading is within 1\% of the reference.

\myparagraph{Training jobs.}
Fig.~\ref{f:jobs}a shows what burst tests cost the training jobs.
With \sys, a training step takes 0.97--2.8\% longer than without burst tests, whereas under direct sharing it takes
19--38\% longer.
Inside the bubbles of the pipeline-parallel job, burst tests obtain 8.8\% of the time of the four GPUs, i.e., 90\,ms per
GPU in every step.
The fine-tuning job has no bubbles, so all of its windows come from induced pauses, under a progress budget of 5\%
(\S\ref{s:sched-progress}).
With the libraries loaded and no burst test, the step time of the distributed jobs changes by at most 0.03\%,
which is within the noise.

\subsection{Accuracy and Throughput of Burst Tests}
\label{s:eval-accuracy}

\myparagraph{Timing accuracy.}
Fig.~\ref{f:accuracy} shows the readings.
Their median indicates whether the timing is accurate, and their spread whether it is repeatable.
Next to the single-GPU service, the median reading with \sys is within 1\% of the reference at every load, and all
893 readings are within 5\%.
Next to the four-GPU service, the median reading of 567 tests is 1.000, and all readings are within 5\%.
The two operators that stand out in Fig.~\ref{f:accuracy}c are transposed 3D convolutions.
They show the same kind of offset on an idle GPU on which another process merely holds memory, so it comes
from sharing the memory of a GPU, not its time.
As Fig.~\ref{f:jobs}b shows, the median reading next to each of the three training jobs is 1.00, and at least
98.6\% of the readings are within 2\%, whereas the median reading under direct sharing is $1.89\times$.

\myparagraph{Throughput.}
\label{s:eval-throughput}
As Fig.~\ref{f:sweep}c shows, burst tests complete at the rate at which they arrive as long as the service has slack.
Under high load or a tight tier, the service leaves less room, and since \sys puts the service first, fewer tests
complete, e.g., 7.2 and 2.5 per minute next to the single-GPU service at high load in the loose and the strict tier.
Running multiple tests at once improves the throughput, because a test holds the GPU for only about 0.4\,s of
its 4.4\,s.
As Fig.~\ref{f:jobs}d and e show for a GPU without a service, eight tests at once finish $3.5\times$ as fast as one
at a time, all of their 72 readings are within 2.0\%, and none of their 3,602 windows overlap.
Direct sharing reaches $4.0\times$, but its median reading is $1.8\times$.
Next to the single-GPU service at medium load in the strict tier, up to eight tests at once finish up to
$2.1\times$ as fast as one at a time, with all readings within 2.6\% and the service within its tier.

\myparagraph{Profilers.}
A profiler that drives the GPU itself, such as Nsight Compute, can also run a profiled call in a window, and next to
the single-GPU service the DRAM traffic that it reports for such a call is within 0.15\% of a dedicated GPU, against
up to 7.6\% more under direct sharing.

\subsection{Bubbles and Induced Pauses}
\label{s:eval-bubble}

\sys obtains an empty GPU in two ways, and Fig.~\ref{f:jobs}c shows which of them each workload offers.
For the pipeline-parallel job, all windows fall into bubbles, and \sys induces no pause.
For the data-parallel job, two thirds of the lent GPU time fall into bubbles.
A service under a steady load almost always has a request in flight, so nearly all of its windows are induced.
When the arrivals at low load come only in the first 10\,s of every 30\,s, about half of the windows and 59--61\% of
the lent GPU time fall into bubbles.
Only three of the 1,820 requests then arrive while a window in a bubble is open, and their TTFT is 19--25\,ms longer
than without \sys.
\sys prefers bubbles because they are cheaper.
A window inside a bubble delays the data-parallel job by 0.65\,ms on average, whereas an induced pause closes its gate
for 51\,ms at the median, since it mostly serves two operators whose trials of 24--30\,ms fit no bubble.

\subsection{Memory Leases}
\label{s:eval-memory}

We run the single-GPU service with the default memory setting of the engine, under which only 2.3\,GiB of the GPU are
free, and submit burst tests that need 40\,GiB each.
Every 200\,s, a burst of requests makes the engine need its memory.
Without memory leases, every test fails with an out-of-memory error.
With leases, all tests complete, and their readings are within 0.16\% of the reference.
As Fig.~\ref{f:lease}a and b show, the engine lends the memory within 1.0\,s at the median and 8.6\,s at most, and it
gets the memory back every time it asks for it.
The daemon terminates the test 0.7--4.6\,ms after the engine has asked for its memory, the first gibibyte is back
0.07--0.50\,s later, and all memory after 1.5\,s at the median.
The lease does not slow the service.
When 28 requests with long prompts arrive together and need 24\,GiB of the cache at once, their median TTFT is
2.83\,s with the lease and 2.84\,s for the service alone, whereas a static split, which shrinks the cache for good by
what the test needs, makes the slowest request of every burst 0.45\,s slower.
With the memory layer loaded and nothing lent, the latency of the service differs by less than 1\% from a run without
the layer.
How much an engine can lend depends on its load.
The memory budget of \S\ref{s:sched-memory} allows 57\,GiB at low load and 15\,GiB at medium load at the median.
As Fig.~\ref{f:lease}c shows, the free blocks are scattered, so only a part of them lies on chunks that are
entirely free.

\myparagraph{Admission.}
Eight burst tests submitted at once need about 32\,GiB next to the single-GPU service at medium
load, where only about 22\,GiB are free.
As Fig.~\ref{f:lease}d shows, without the admission ledger of \S\ref{s:sandbox-memory}, 10 of the 24 tests fail
with an out-of-memory error, and three convolutions that complete report $1.7\times$, $2.2\times$ and $4.1\times$
their time on a dedicated GPU.
We reproduce the largest deviation on an idle GPU with less than about 5\,GiB free.
With the ledger, all 24 tests complete, and all readings are within 1.4\%.
Accurate timing thus needs admission of memory as well as exclusive windows.

\subsection{Switching Overhead and Fault Isolation}
\label{s:eval-switch}

\myparagraph{Overhead.}
A service with the host library loaded and no burst test performs like one without it.
At medium load, its p99 TTFT is 112\,ms compared with 109\,ms, and its time per token is 11.6\,ms in both
cases.
A switch costs the drain, which takes 9--11\,ms at the median at low and medium load and 12--18\,ms at high load.
An empty window of 4.9\,ms delays the token gaps that it overlaps by 5.0\,ms at the median and by 13.7\,ms at
p95, i.e., by the window itself and, in the tail, by the drain as well.
With tests arriving at 8 per minute, the service is paused for 7--17\% of the time, as Fig.~\ref{f:guard}a shows.
\label{s:eval-ablation}
On the four-GPU service, aligning the workers at the launches of whole graphs (\S\ref{s:switch-clean}), as in
\S\ref{s:eval-long}, lets 8.4 instead of 5.0 tests per minute complete at medium load in the loose tier.

With a 27\,GiB KV cache at high load, lending without the capacity rule of \S\ref{s:sched-capacity} fills the cache
for 7\% of the time (Fig.~\ref{f:guard}b), up to 44 requests wait, and the p99 TTFT rises from 183 to 710\,ms.
With the rule, no request waits, the TTFT is 200\,ms, and 3.9 instead of 7.5 tests per minute complete.

\myparagraph{Fault isolation.}
\label{s:eval-sandbox}
We let a burst test fail inside a window next to the single-GPU service at medium load in the strict tier, three
times per type of fault.
\sys contains all eight types of faults.
They are a kill, an abort with a core dump, an assertion inside a kernel, an out-of-bounds write, a kernel of 1.5\,s
under a window limit of 60\,ms, allocation until the driver refuses, memory filled up to the last 64\,MiB, and a kernel
that never ends.
None of the about 2,100 requests that follow each fault fails or times out, and the service stays within its tier in
every run.
For the kernel that never ends, the arbiter terminates the test after the grace period of \S\ref{s:sandbox-time},
one second here.
The test is off the GPU 1.2--1.3\,s after its window was revoked, and a legitimate kernel of 0.4\,s is not terminated.
Without the grace period, the median time per token rises from 11.4\,ms to 44.6\,ms, as Fig.~\ref{f:guard}c and d
show.
Fig.~\ref{f:guard}d also shows the same faults with the engine and the tests under one MPS server.
A killed test with work in flight or an out-of-bounds write makes the engine exit in all three runs, and
2,077 of 2,090 and 2,098 of 2,115 of the requests that follow fail.

\section{Related Work}
\label{s:related}

\myparagraph{Preemption and co-location on GPUs.}
Earlier work preempts GPU kernels in hardware~\cite{tanasic-isca14,chimera-asplos15} or by transforming
them~\cite{effisha-ppopp17,flep-asplos17}.
PipeSwitch~\cite{pipeswitch-osdi20} and REEF~\cite{reef-osdi22} preempt a job within milliseconds or microseconds, and
XSched~\cite{xsched-osdi25} and GPreempt~\cite{gpreempt-atc25} generalize preemption across devices and workloads.
Gandiva~\cite{gandiva-osdi18}, Salus~\cite{salus}, AntMan~\cite{antman-osdi20}, Zico~\cite{zico-atc21}, TGS~\cite{tgs-nsdi23},
Orion~\cite{orion-eurosys24}, Tally~\cite{tally-asplos25}, Krypton~\cite{krypton-atc25},
ConServe~\cite{conserve}, MuxServe~\cite{muxserve-icml24} and Aegaeon~\cite{aegaeon-sosp25} share a GPU between jobs at the level of iterations, operators, kernels or tokens, and bound
the interference on the high-priority job~\cite{timegraph-atc11,gdev-atc12}.
LithOS~\cite{lithos-sosp25} and MorphX~\cite{morphx-sosp26} divide the compute units of a GPU between running kernels.
All of them protect one side.
The low-priority job is slowed down, restarted or reset when it yields, which is fatal for a measurement.
\sys protects both sides.

\myparagraph{Measurement fidelity.}
KREX~\cite{krex} makes marked regions of concurrent benchmarks mutually exclusive on one GPU.
However, KREX cannot protect resident workloads, since a region blocks them for its whole length, nor can it use
idle bubbles or reserved memory.

\myparagraph{Bubbles and elastic memory.}
FreeRide~\cite{freeride} and PipeFill~\cite{pipefill} run best-effort side tasks in the bubbles of pipeline-parallel
training, which they manage from inside the training framework, and Hwang and Ahn~\cite{pp-serving-osdi26} remove the
bubbles of a pipeline-parallel serving engine.
\sys detects bubbles at the driver and communication interfaces of an unmodified workload and verifies that the
workload submits nothing during a window.
Prism~\cite{prism-osdi26} moves memory between co-located LLM engines that run its balloon driver, and
Nixie~\cite{nixie-osdi26} moves the memory of a user's applications between the GPU and the host.
\sys lends the unused part of an engine's reservation to any test process and revokes the lease by terminating
the test, which only a short and repeatable borrower permits.

\myparagraph{Serving systems and CPU co-location.}
Serving systems~\cite{alpaserve-osdi23,clockwork-osdi20,shepherd-nsdi23,paella-sosp23,orca-osdi22,sarathi-osdi24,distserve-osdi24,splitwise-isca24,llumnix-osdi24}
schedule against latency bounds inside the engine, whereas \sys reads them from outside and converts their
slack into time for other work.
On CPUs, schedulers give latency-critical services and batch jobs different
cores~\cite{bubbleup-micro11,borg-eurosys15,heracles-isca15,perfiso-atc18,shenango-nsdi19,caladan-osdi20}.
A GPU cannot be divided in this way for a measurement, so \sys divides time.

\section{Conclusion}
\label{s:conclusion}

\sys lets burst tests and resident workloads share GPUs through stream-boundary switching, elastic isolation domains
and an SLO-aware co-scheduler.
In our evaluation, benchmarks report times within 1\% of a dedicated GPU at the median, a service that meets its SLO
alone also meets it next to burst tests, and a pipeline-parallel training job gives burst tests 8.8\% of its GPU
time while its steps take 0.97\% longer.

\bibliographystyle{plain}
\bibliography{refs}
\end{document}